\documentclass[10pt,conference]{IEEEtran}
\IEEEoverridecommandlockouts

\usepackage[flushleft]{threeparttable}
\usepackage{cite}
\usepackage{amsmath,amssymb,amsfonts}
\usepackage{algorithm}
\usepackage{algpseudocode}
\usepackage{amsmath}
\usepackage[final]{graphicx}
\usepackage{textcomp}
\usepackage[usenames,dvipsnames]{xcolor}
\usepackage{pifont}
\usepackage{amsmath}

\usepackage[numbers,sort&compress]{natbib}

\usepackage{url}

\usepackage{lipsum,tabularx}

\usepackage{multicol}
\usepackage{multirow}
\usepackage{amssymb}

\usepackage{colortbl}
\usepackage{booktabs}
\usepackage{setspace}

\usepackage[hidelinks,breaklinks,colorlinks]{hyperref}
\hypersetup{
  pdftitle={EVOTEST: Self-Evolving Agent for Test Suite Generation with Repository Context},
  pdfauthor={Shuai Liu, Chang Sun, Xiaoyu Zhang, Ruite Fei, Chenwei Tian, Tianlin Li, Weisong Sun, Chao Shen},
  linkcolor={blue!70!black},
  citecolor={red!70!black},
  urlcolor={blue!70!black}
}
\def\Snospace~{\S{}}

\usepackage[T1]{fontenc}

\usepackage{balance}

\usepackage{bm}
\usepackage{fp}
\usepackage{siunitx}
\usepackage{amsthm}

\usepackage[labelfont=bf,font=small,skip=5pt]{caption}
\usepackage{subcaption}

\usepackage{comment}

\usepackage{fancyhdr}
\usepackage{tikz}

\usepackage{xspace}

\newcommand{\boxbeg}{
  \vspace{2px}
  \noindent\begin{tabular}{|l|}\hline
    \begin{minipage}{3.2in}
      \vspace{2px}
      \noindent
      }

      \newcommand{\boxend}{
      \vspace{2px}
    \end{minipage} \\ \hline
  \end{tabular}
  \vspace{-10pt}
}

\usepackage{mdframed}
\newcounter{finding}
\newcommand{\finding}[1]{\refstepcounter{finding}
    \begin{mdframed}[linecolor=gray,roundcorner=12pt,backgroundcolor=gray!15,linewidth=3pt,innerleftmargin=2pt, leftmargin=0cm,rightmargin=0cm,topline=false,bottomline=false,rightline = false]
    \textbf{Answer to RQ\arabic{finding}:} #1
    \end{mdframed}
}

\def\BibTeX{{\rm B\kern-.05em{\sc i\kern-.025em b}\kern-.08em
    T\kern-.1667em\lower.7ex\hbox{E}\kern-.125emX}}

\begin{document}

\newcommand{\sys}{\mbox{\textsc{EvoTest}}\xspace}

\title{\sys: Self-Evolving Agent for Test Suite Generation with Repository Context}

\author{%
\IEEEauthorblockN{Shuai Liu}
\IEEEauthorblockA{Xi'an Jiaotong University\\
Xi'an, China\\
sh\_liu@mail.xjtu.edu.cn}
\and
\IEEEauthorblockN{Chang Sun}
\IEEEauthorblockA{Xi'an Jiaotong University\\
Xi'an, China\\
sunc@stu.xjtu.edu.cn}
\and
\IEEEauthorblockN{Xiaoyu Zhang\textsuperscript{*}}
\IEEEauthorblockA{Nanyang Technological University\\
Singapore\\
xiaoyu.zhang@ntu.edu.sg}
\and
\IEEEauthorblockN{Ruite Fei}
\IEEEauthorblockA{Xi'an Jiaotong University\\
Xi'an, China\\
fruit666233@stu.xjtu.edu.cn}
\and
\IEEEauthorblockN{Chenwei Tian}
\IEEEauthorblockA{Xi'an Jiaotong University\\
Xi'an, China\\
2216113609@stu.xjtu.edu.cn}
\and
\IEEEauthorblockN{Tianlin Li}
\IEEEauthorblockA{Beihang University\\
Beijing, China\\
tianlin001@buaa.edu.cn}
\and
\IEEEauthorblockN{Weisong Sun}
\IEEEauthorblockA{Nanyang Technological University\\
Singapore\\
weisong.sun@ntu.edu.sg}
\and
\IEEEauthorblockN{Chao Shen}
\IEEEauthorblockA{Xi'an Jiaotong University\\
Xi'an, China\\
chaoshen@xjtu.edu.cn}
\thanks{*Corresponding author.}
}

\maketitle

\begin{abstract}
Large Language Models (LLMs) have demonstrated significant potential in autonomous software engineering, yet test suite generation with repository context remains challenging due to structural blindness, coarse-grained feedback, and repeated failures.
To address these limitations, we propose \sys, a self-evolving agent that formulates test generation as a continuous closed-loop exploratory process over repository contexts.
\sys first constructs lightweight structural abstractions of repository entities and dependencies to provide explicit execution constraints and mitigate hallucinated test generation.
It then employs a coverage-guided feedback module that transforms raw runtime coverage into structured exploration reports governed by control-flow constraints, enabling targeted exploration of previously uncovered execution paths.
Finally, \sys incorporates an experience memory system that continuously summarizes and reuses repository conventions and debugging knowledge across tasks to prevent repeated failures and improve generation efficiency.
We evaluate \sys on two real-world test generation benchmarks against three representative baselines. The results show that \sys outperforms the best comparable baseline on each metric by up to 16.25 percentage points in Any Pass@1 and 12.37 percentage points in Line Coverage.
Ablation studies and case analysis further confirm the effectiveness of the three modules designed in \sys.
\end{abstract}


\section{Introduction}
\label{sec:intro}

Large Language Models (LLMs) have fundamentally reshaped software engineering (SE) by empowering autonomous coding agents with strong contextual understanding over source code, natural language requirements, and execution logs~\cite{yang2024sweagent,zhang2024autocoderover}.
Different from traditional SE techniques that only integrate rigid programmatic analysis with flexible natural-language guidance in a single interaction loop, modern LLM-driven coding agents can natively operate within executable code repository environments.
They can autonomously handle cross-file dependencies, invoke external tools, execute programs, and iteratively refine code scripts based on runtime interactions.
Consequently, repository SE tasks that span automated debugging, project-scale code generation, and test synthesis have shown promising prospects~\cite{zhang2023repocoder,liu2024graphcoder,jain2025testforge}.

Among these SE tasks in repositories, test suite generation exposes a critical tension between local testing targets and global execution constraints.
While an agent is typically tasked with generating tests for a localized file or function, the executability and behavioral validity of these tests inherently depend on distributed repository knowledge, such as import paths, object construction protocols, implicit dependency initialization, and project-specific testing conventions~\cite{jain2024testgeneval,gu2026panta}.
Therefore, effective repository-aware test suite generation requires agents to synthesize tests for local targets while leveraging repository-wide structural contexts, execution dependencies, and accumulated testing experience.
Such capability is essential for achieving high test coverage, exposing hidden regression issues, and reducing the manual effort required to maintain large-scale software repositories.

Recent test suite generation research has explored several promising directions~\cite{jain2025testforge,jain2024testgeneval,gu2026panta}. While these approaches improve upon static prompting by incorporating source context or runtime feedback, they still face three key limitations when repository-wide context must be integrated into iterative test generation.
\ding{182} \textit{Hallucinations and errors in generated tests} (structural blindness).
Existing methods~\cite{jain2025testforge,jain2024testgeneval} primarily rely on implicit inference from raw repository context without explicit structural guidance, often producing hallucinated imports, incompatible object initializations, or invalid API calls before reaching meaningful program logic.
\ding{183} \textit{Ineffective guidance for test refinement} (coarse-grained feedback).
Current feedback mechanisms rely on coarse signals such as pass/fail outcomes or line coverage statistics~\cite{jain2025testforge,gu2026panta}, which confirm execution outcomes but provide limited guidance on the unsatisfied control-flow conditions required for deeper behavioral exploration.
\ding{184} \textit{Repeated failures across tasks} (repeated failures).
Existing test-generation methods typically process each target independently~\cite{jain2025testforge,gu2026panta,shen2026mem2actbench}, discarding repository-specific conventions and debugging experiences instead of accumulating reusable knowledge across tasks. Consequently, similar failures are repeatedly rediscovered through redundant trial-and-error.

To address these challenges, we propose \sys, a self-evolving agent for repository-aware test suite generation, which formulates the task as a continuous closed-loop exploratory interaction with an executable environment.
\sys integrates three coupled modules into a common CodeAct-style coding agent workflow to generate effective test suites and systematically explore target repositories.
The workflow begins with the \textit{Structural Analysis} module, which proactively inspects the target file to extract a lightweight, execution-critical structural abstraction before generating tests.
This module establishes explicit execution boundaries and dependency rules and effectively mitigates the first limitation of structural blindness.
Grounded by these abstractions, the agent initiates an iterative generation, execution, and repair loop.
In each iteration, the generated test suites are deployed and executed within an isolated sandbox environment to harvest raw runtime traces.
These signals are then channeled into the \textit{Coverage-Guided Feedback} module, which maps uncovered program locations back to their governing control-flow constructs and synthesizes a structured exploration report to direct the subsequent refinement step.
Therefore, it successfully overcomes the second limitation of coarse-grained feedback.
Finally, throughout this loop, successful execution trajectories and error-resolution chains are dynamically summarized and captured by the \textit{Experience Memory System}.
This memory system then reuses the summarized insights and knowledge to improve the generated test quality, addressing the third limitation of repeated failures.
Conceptually, \sys brings two shifts to repository-aware test generation. First, coverage feedback moves from a passive measurement to actionable exploration objectives, because each uncovered line is attributed to the control-flow condition that governs its reachability. Second, the agent evolves by accumulating outcome-validated experience across tasks instead of rediscovering the same conventions and fixes for each target.

We evaluate \sys on two repository-scale benchmarks, \textsc{TestGenEval-Lite}~\cite{jain2024testgeneval} and \textsc{RepoExploreBench}~\cite{amayuelas2026planning}. On \textsc{TestGenEval-Lite}, \sys generates at least one executable test for 90.00\% of targets (Any Pass@1) and achieves 69.31\% Line Coverage, outperforming TestForge by 16.25 and 10.56 percentage points. On \textsc{RepoExploreBench}, it also achieves the highest Branch Coverage of 63.58\%.

These results confirm that \sys can effectively solve existing limitations and generate test suites to explore diverse branches and lines of the target repositories.

Our contributions are as follows.

\begin{itemize}
    \item We characterize the unique challenges arising from incorporating repository-wide context into test suite generation and identify three critical limitations of existing test generation approaches.

    \item We propose \sys, to our knowledge the first self-evolving agent for repository-aware test suite generation, which turns coverage gaps into reachability-guided exploration objectives and accumulates outcome-validated experience across tasks.

    \item We conduct extensive experiments across two real-world repository benchmarks, demonstrating consistent improvements in test executability, structural exploration, and fault-revealing capability over state-of-the-art baselines across multiple evaluation metrics.

    \item We publicly release the implementation, benchmark scripts, and necessary experimental results to support reproducibility and future research.
\end{itemize}

\section{Background}
\label{sec:bg}

\subsection{LLM-Based Coding Agents}
\label{subsec:bg_agent}

Recent advances in large language models (LLMs) have enabled autonomous coding agents that interact with executable software environments through iterative reasoning and action execution. Among existing paradigms, CodeAct-style agents have emerged as a dominant framework by unifying reasoning and tool invocation within a common action space. Rather than generating solutions in a single step, these agents iteratively perform thought-action-observation cycles, allowing them to inspect source code, invoke tools, execute programs, and refine their behavior based on runtime feedback.

\begin{figure}[t]
    \centering
    \includegraphics[width=0.98\linewidth]{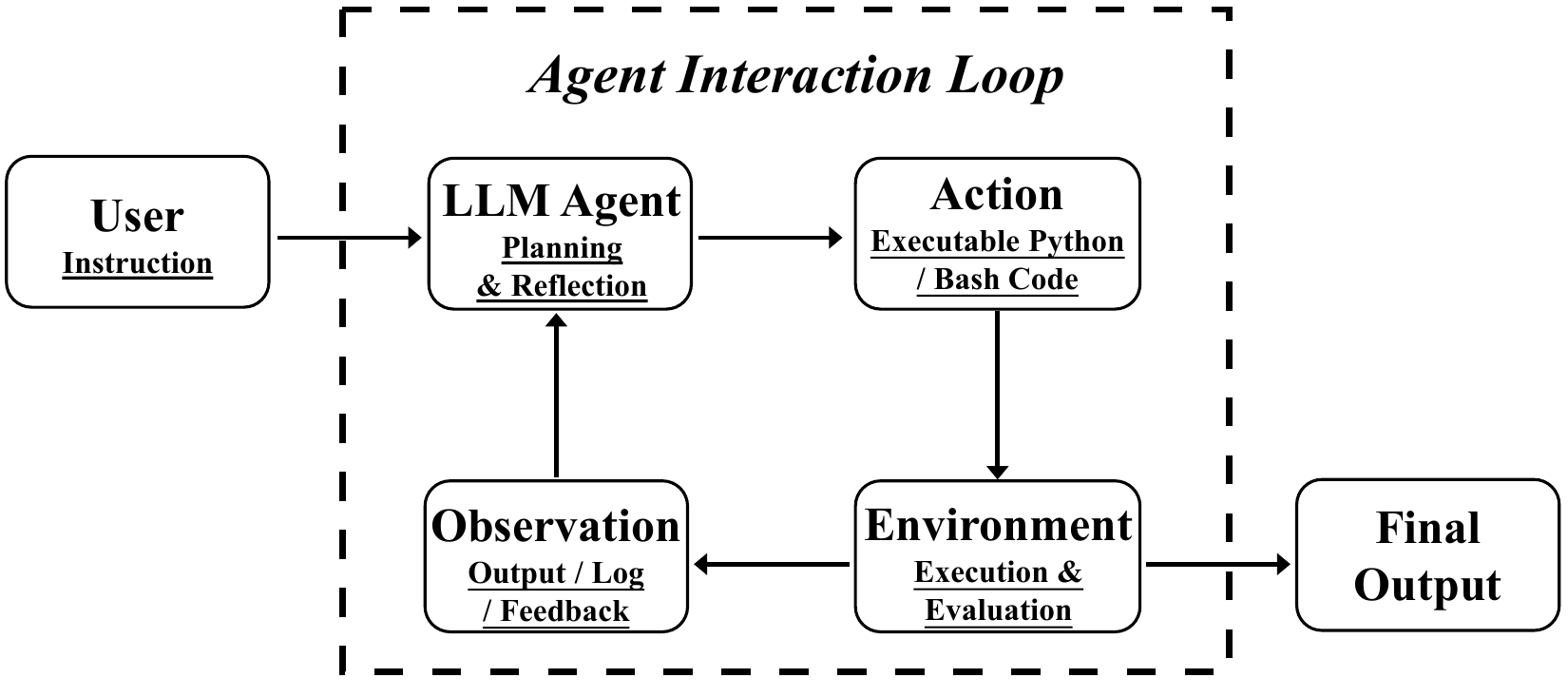}
    \caption{Demo of Common Coding Agent Workflow.}
    \label{fig:bg_codeact}
\end{figure}

As illustrated in \autoref{fig:bg_codeact}, representative systems such as CodeAct~\cite{wang2024executable}, OpenHands~\cite{opendevin2024}, SWE-Agent~\cite{yang2024sweagent}, and AutoCodeRover~\cite{zhang2024autocoderover} adopt this interactive paradigm to solve complex software engineering tasks. Retrieval-augmented variants such as RepoCoder~\cite{zhang2023repocoder} and GraphCoder~\cite{liu2024graphcoder} further enhance agent performance by incorporating additional contextual information during reasoning and execution.

Despite their effectiveness, most coding agents optimize only within individual task trajectories and lack mechanisms for accumulating experience across tasks. Consequently, similar debugging strategies, reasoning patterns, and execution knowledge are repeatedly rediscovered instead of being retained and reused~\cite{sahoo2026agentlens,liu2026graphectory}.

\subsection{Memory in LLM Agents}
\label{subsec:bg_memory}

Memory mechanisms extend LLM agents beyond single interactions by enabling reuse of past experience. Existing designs address what to store, how to represent it, and how to retrieve it~\cite{du2026memorysurvey}.

Prior work explores diverse strategies, including persistent observation streams (Generative Agents~\cite{park2023generative}), reflective failure summaries (Reflexion~\cite{shinn2023reflexion}), trajectory-derived lessons (ExpeL~\cite{zhao2023expel}), and lifelong skill libraries (Voyager~\cite{wang2023voyager}). Architectural approaches such as MemGPT~\cite{packer2024memgpt} and MemoryBank~\cite{zhong2024memorybank} focus on long-term storage and forgetting mechanisms, while Self-RAG~\cite{asai2024selfrag} introduces adaptive retrieval control. In software engineering, ExpeRepair~\cite{mu2026experrepair} separates episodic and semantic debugging memories~\cite{tulving1972episodic}.

These studies demonstrate the effectiveness of memory for cross-task adaptation. However, software engineering repositories additionally contain rich structural dependencies and project-specific conventions, creating new opportunities for memory systems that can capture and reuse such information.
\subsection{Repository-Aware Test Suite Generation}
\label{subsec:bg_testgen}

Automated test generation aims to improve software quality by exposing program behaviors. Classical approaches include search-based testing~\cite{mcminn2004search,fraser2011evosuite}, random testing (e.g., Randoop~\cite{pacheco2007randoop}), symbolic and concolic execution (e.g., KLEE~\cite{cadar2008klee}, DART~\cite{godefroid2005dart}), and coverage-guided fuzzing (e.g., AFL~\cite{zalewski2013afl}). These methods rely heavily on execution feedback to guide exploration.

Recent LLM-based approaches use program semantics for test synthesis, as exemplified by frameworks like ChatUniTest~\cite{chen2024chatunitest} and CodaMOSA~\cite{lemieux2023codamosa}. To further navigate complex runtime behaviors, contemporary testing systems increasingly incorporate iterative execution feedback to continuously repair and refine tests, including TestWeaver~\cite{le2026testweaver}, Panta~\cite{gu2026panta}, TestForge~\cite{jain2025testforge}, and CoverUp~\cite{pizzorno2025coverup}. Benchmarks such as TestGenEval~\cite{jain2024testgeneval} provide standardized evaluation for these iterative capabilities. PALM~\cite{wu2026palm} pursues a different strategy and enumerates program paths at the AST level, instantiating each path as an executable variant with embedded assertions. \sys starts from the uncovered lines that an execution leaves behind rather than from a precomputed path set.

Although repository context is increasingly incorporated into modern test generation systems, most existing approaches still formulate test generation as an isolated task centered on a target function or module. In practice, however, the executability and effectiveness of generated tests often depend on repository-wide knowledge, including dependency structures, initialization protocols, testing conventions, and reusable debugging experience. Such information extends beyond the local testing target and cannot be fully captured by traditional formulations that treat each generation task independently.

Moreover, software repositories often exhibit recurring testing patterns, such as fixture organization, assertion styles, mocking strategies, and common debugging practices~\cite{greiler2013fixtures,palomba2016diffusion,kim2021secret}. These regularities suggest that successful testing knowledge accumulated from previous tasks can be reused to facilitate future test generation. Therefore, generating tests in repository environments requires agents not only to reason over repository context, but also to continuously accumulate and reuse experience throughout the exploration process.

To capture these characteristics, we consider \textit{repository-aware test suite generation}, where agents generate test suites for target modules while explicitly leveraging repository-wide context, execution dependencies, and accumulated experience. Let $\mathcal{P}$ denote a software repository, $f$ a target program element under test, $C(\mathcal{P})$ the repository context available to the agent, and $S$ the existing test suite. Formally, repository-aware test suite generation can be formulated as

\begin{equation}
T = \mathcal{G}(f, C(\mathcal{P}), S),
\end{equation}

where $\mathcal{G}$ denotes an iterative repository-aware test generation process that leverages repository context while progressively incorporating execution feedback and accumulated experience across successive iterations.

Repository context may include dependency relationships, repository conventions, existing tests, execution outcomes, and reusable debugging knowledge. Using such information enables agents to generate more executable tests, explore previously uncovered behaviors, and avoid repeatedly rediscovering similar solutions across related tasks.

From this perspective, repository-aware test suite generation can be viewed as an experience-guided exploration problem. An agent continuously generates tests, executes them, analyzes execution outcomes, and accumulates reusable knowledge for future tasks. Coverage gaps reveal unexplored behaviors, while accumulated experience supports more effective exploration over time. This perspective directly motivates the design of \sys.

\section{Motivation}
\label{sec:motivation}

\begin{figure}[t]
    \centering
    \includegraphics[width=0.98\columnwidth]{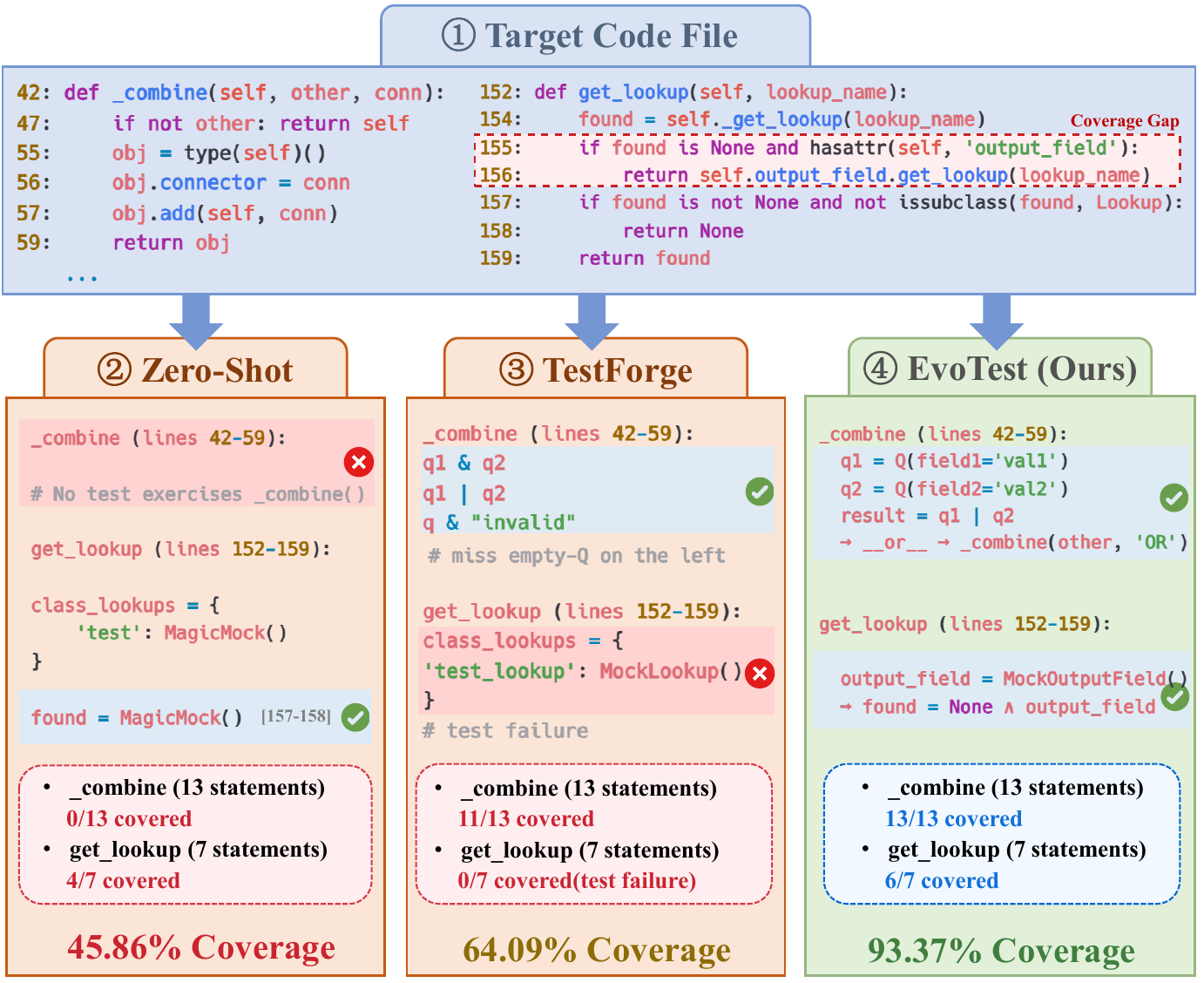}
    \caption{A Motivation Case on Test Generation in Repository-Scale Codebases}
\label{fig:motivating_example}
\end{figure}

\autoref{fig:motivating_example} presents a motivating example that drives the design of \sys.
In this scenario, we perform two representative test suite generation methods (i.e., `Zero-shot'~\cite{jain2024testgeneval} and `TestForge'~\cite{jain2025testforge}) on Django, a large and widely used Python web framework~\cite{jain2024testgeneval,pan2025aster}.
Each method receives a target function within the repository context and must synthesize an executable test suite that satisfies realistic dependency and initialization constraints (\autoref{subsec:bg_testgen}).
Specifically, this case focuses on the \texttt{\_combine()} and \texttt{get\_lookup()} functions (\ding{172}).
These functions contain multiple guarded execution paths. Notably, \texttt{\_combine()} includes an implicit operator-overloading path through \texttt{\_\_or\_\_}, while \texttt{get\_lookup()} contains a dynamic fallback path (line 156) that is only reachable when \texttt{found = None} and \texttt{output\_field} exists simultaneously.

During generation, the two baselines cover different subsets of the execution paths. Collectively, they reach several shallow paths, yet fail to systematically explore the remaining guarded behaviors that require repository-specific object construction and initialization knowledge.
First, the Zero-shot method (\ding{173}) relies entirely on the LLM to generate syntactically plausible test code based on the given prompt.
However, since it remains blind to the global structural constraints governing valid object construction and API invocation, the generated test suites often fail before exercising deeper program logic, resulting in a low file-level line coverage of 45.86\% (\textit{Limitation~1}).
TestForge further introduces an iterative loop to the LLM-based test suite generation process, and increases file-level line coverage to 64.09\% (\ding{174}) after several iterations.
However, its exploration stalls at this stage.
For \texttt{\_combine()}, TestForge tests an empty right operand but omits the case with an empty left operand and a non-empty right operand. Line-level coverage identifies the unexplored regions but does not express the input conditions needed to reach them (\textit{Limitation~2})~\cite{jain2025testforge,le2026testweaver}. For \texttt{get\_lookup()}, the generated test instantiates a \texttt{Lookup} subclass without the required \texttt{lhs} and \texttt{rhs} arguments and fails before the intended lookup call.

Furthermore, broader observations reveal that such baseline methods frequently repeat the exact same errors across iterations (e.g., TestForge crashed 306 times in 160 generations across 100 cases due to the same missing setups).
The repeating failures fundamentally limit the efficiency and practical usability of existing test generation methods (\textit{Limitation~3}).

To overcome these limitations, we propose \sys, which integrates three collaborative mechanisms to systematically explore repositories and generate high-quality test suites (\ding{175}).
First, to address structural blindness, \sys constructs a structural abstraction of the target file.
This ensures that generation is grounded in explicit execution constraints rather than implicit LLM assumptions, enabling the agent to correctly instantiate valid \texttt{Q()} objects and fully exercise the execution paths within \texttt{\_combine()}.
Second, to break through coverage plateaus, \sys transforms raw runtime coverage into a structured exploration report with fine-grained feedback.
By attributing uncovered lines to their governing control-flow conditions, it provides the agent with explicit exploration objectives. For instance, \sys guides the agent to introduce a valid \texttt{MockOutputField()} setup, thereby satisfying the prerequisite for the dynamic fallback path in \texttt{get\_lookup()} and replacing blind trial-and-error with goal-oriented refinement.
The detailed feedback generation process for this motivating example is presented in \autoref{fig:feedback_example}.
Finally, to improve the generation efficiency, \sys continuously extracts reusable debugging knowledge from successful execution traces and consolidates it into a persistent memory system for cross-task reuse.
Driven by these improvements, \sys ultimately achieves 93.37\% file-level line coverage, covering 19 of the 20 statements and successfully exercising the previously uncovered operator-overloading and dynamic fallback paths missed by the baselines.

\section{System Design}
\label{sec:design}

\begin{figure}[t]
    \centering
    \footnotesize
    \includegraphics[width=\columnwidth]{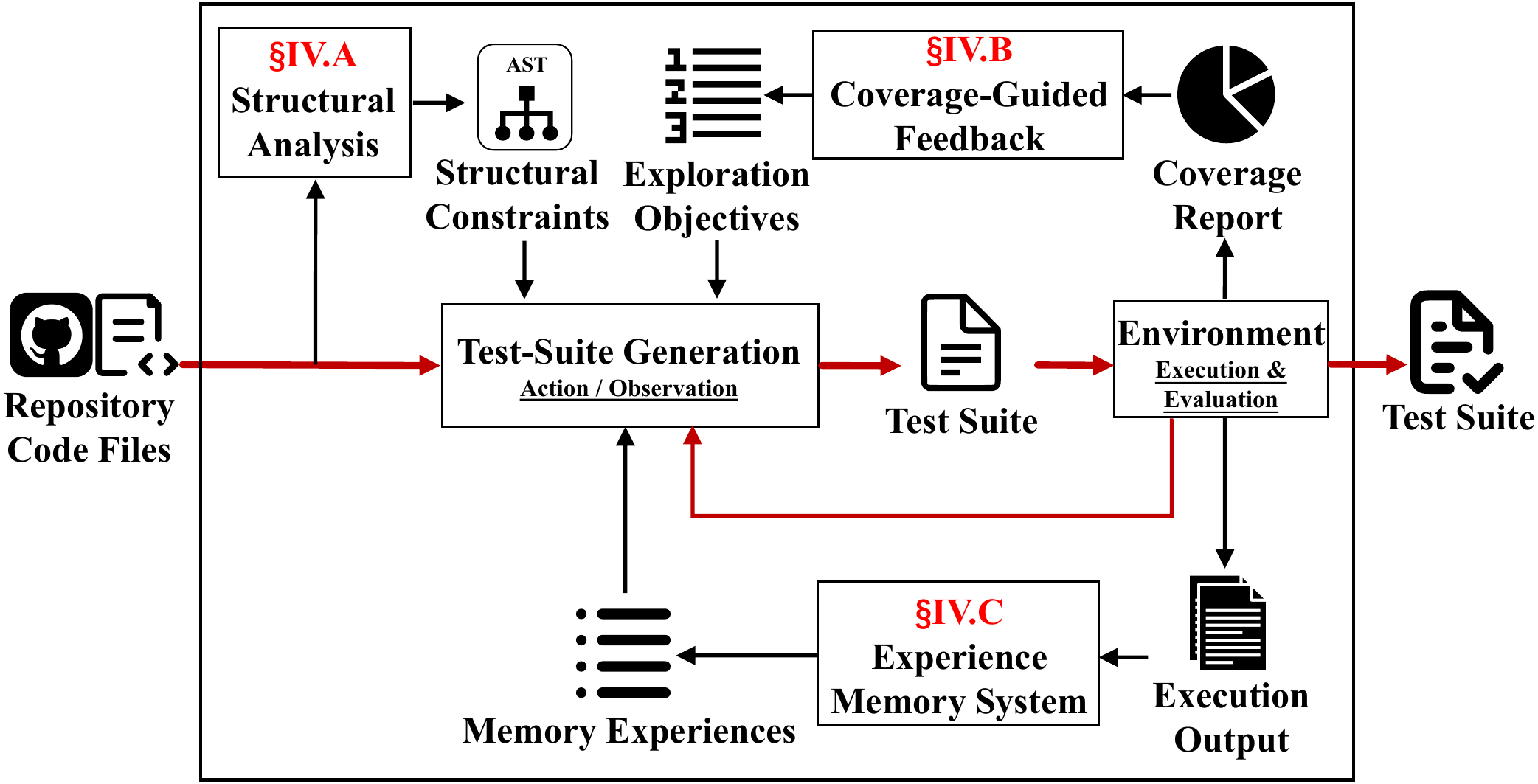}
    \caption{Overview of \sys Workflow.}
    \label{fig:system}
\end{figure}

\sys is a self-evolving agent~\cite{gao2025selfevolvingagents} designed for repository-aware test suite generation.
It retains the common agent loop in~\autoref{subsec:bg_agent} as the central controller.
As shown in the red trajectory in~\autoref{fig:system}, this foundational loop still follows the standard generation, execution, and evaluation process.
Based on this loop, \sys introduces three modules to generate effective test suites for files in the repository, namely, \textit{Structural Analysis}, \textit{Coverage-Guided Feedback}, and \textit{Experience Memory System}.

Given a target repository, a target file to be tested, and the generation budget, \sys outputs an executable test suite and its final coverage report following the workflow below.
In this section, \textit{refinement} denotes revising a generated test suite to resolve execution failures or to raise coverage of the target repository. It does not refer to modifying the repository source code.
Specifically, before initiating the generation process, the \textit{Structural Analysis} (\autoref{subsec:static}) module inspects the target file and extracts a structural abstraction to prevent the internal LLM from hallucinating invalid dependencies during test suite generation.
The abstraction will be passed to the LLM with system inputs to generate the test suite, which is then deployed to the execution and evaluation sandbox.
Then, the \textit{Coverage-Guided Feedback} (\autoref{subsec:coverage}) module intercepts the resulting coverage reports.
It semantically transforms these raw execution statistics into explicit, constraint-oriented exploration objectives, thereby effectively directing the agent toward unresolved control-flow regions in the subsequent generation iteration.
Parallel to the coverage feedback, the \textit{Experience Memory System} (\autoref{subsec:memory}) continuously monitors the detailed execution outputs.
When generated tests fail to execute, it retrieves relevant failure-resolution knowledge to guide the LLM to refine the test suites and fix the failures in the next iteration.
When tests succeed and improve coverage, it extracts reusable testing conventions and resolution knowledge from the verified trajectory, thereby reducing the repetition of historical errors.
The entire loop naturally terminates when coverage improvement saturates or the interaction budget is exhausted.

During the above process, the \textit{Structural Analysis} module constrains \textit{what} \sys is allowed to generate, the \textit{Coverage-Guided Feedback} module dictates \textit{where} the agent should explore next, and the \textit{Experience Memory System} module determines \textit{which} prior failure-resolution insights the agent could reuse to avoid redundant failures.
By seamlessly integrating these three modules into the common agent loop, \sys achieves effective test suite generation with high coverage for the target repository.

\subsection{Structural Analysis}
\label{subsec:static}

To address the first limitation of structural blindness, \sys first performs Structural Analysis to extract callable interfaces, dependencies, and repository-specific constraints before test generation.
Before gathering feedback and refining the test suite, the first step is to synthesize an initial executable test suite.
To understand the limitation and failures of existing methods, we manually analyzed 100 failed LLM-based zero-shot generation trials~\cite{jain2025testforge,pan2025aster}.
We observed that without explicit structural guidance, the LLM often hallucinates the dependencies and incorrectly generates imports, object initializations, and invocation protocols based solely on raw code snippets.
The key insight is to provide the LLM with a set of constraints specific to execution to govern effective test generation.
Therefore, this module takes the target file as input and extracts a compact structural constraint context $\mathcal{S}_{str}$.

Different from general-purpose repository retrievers~\cite{zhang2023repocoder,liu2024graphcoder}, the structural constraint context $\mathcal{S}_{str}$ in \sys is selective and testability-oriented, including three categories of code-level constraints.
\ding{182} \textit{Executable entry points} that expose classes, functions, signatures, and expected behaviors for test construction.
\ding{183} \textit{Dependency constraints} that identify the non-standard-library imports required for test reproduction.
\ding{184} \textit{Failure-oriented constraints} that expose the exception types a function raises to support negative test generation and failure-aware exploration.
Note that this module provides a static, target-specific abstraction that fundamentally differs from the constraint memory (\autoref{subsec:memory}), which stores experience-derived, repository-wide conventions rather than explicitly declared local structures.

This abstraction comes from an extractor that reads the target file's syntax tree in a single deterministic pass. It keeps interface-level information and drops function bodies, so the resulting context follows the interface surface of the target file rather than the size of the repository. The extractor calls no LLM, and it cannot see bindings created at runtime such as monkey-patching and metaclass-registered entry points. We detail the concrete fields and tooling in \autoref{sec:setup}.

Before test generation, \sys injects $\mathcal{S}_{str}$ into the LLM's prompt as an explicit API contract, shifting the initial generation phase from implicit interface guessing to constraint-aware generation.
Once an executable test suite is successfully synthesized, \sys can use the runtime feedback and execution results to systematically guide further exploration (\autoref{subsec:coverage} and \autoref{subsec:memory}).

\subsection{Coverage-Guided Feedback}
\label{subsec:coverage}

To address the second limitation of coarse-grained feedback, \sys converts coverage feedback into constraint-oriented exploration objectives that explicitly describe the conditions required to reach uncovered behaviors.
Therefore, this module consumes the execution results of the current test suite (e.g., runtime status, logs, uncovered lines) and outputs constraint-oriented exploration objectives $\mathcal{T}$ packaged in a structured report $\mathcal{F}$.

Raw coverage signals in prior work~\cite{jain2025testforge,zalewski2013afl,pizzorno2025coverup,gu2026panta} merely indicate \textit{where} execution failed to reach, without explaining the underlying conditions governing these missing regions and branches, making it difficult to effectively cover these branches and improve coverage in subsequent generation and refinement.
\sys addresses this limitation by lifting coverage feedback from isolated source lines to control-flow semantics.
It first performs lightweight static analysis to extract branch predicates and then synthesizes natural-language exploration objectives to guide the LLM toward unexplored execution paths.

\noindent
\(\bullet\)
{\bf Semantic Attribution of Missing Branches.}
This stage maps uncovered lines of current test suites to the specific control-flow decisions governing their reachability.
Let $G$ represent the hierarchical control-flow tree built from the repository AST, and $L_{\text{miss}}$ denote the set of uncovered lines.
To avoid ambiguity, \sys attributes each line $l \in L_{\text{miss}}$ exclusively to its nearest enclosing control-flow node $n \in G$.

Specifically, we define the direct coverage surface of $n$ as its immediate body excluding any nested structures:
\begin{equation}
L_{\text{direct}}(n) = L_{\text{body}}(n) \setminus L_{\text{nested}}(n).
\end{equation}
A node $n$ is identified as an exploration target if $L_{\text{direct}}(n) \cap L_{\text{miss}} \neq \emptyset$.

For each target node, \sys traces the path from the root to accumulate the required branch outcomes $\mathcal{C}$ (e.g., predicates for conditionals, entry conditions for loops).
These form a reachability condition:
\begin{equation}
\Phi = \bigwedge_{c \in \mathcal{C}} c
\end{equation}
Rather than a strict solver formula, $\Phi$ acts as a concise semantic hint, enabling the model to understand exactly which preconditions must be satisfied to reach the target region.
The attribution procedure is deterministic, so identical execution traces and syntax trees yield the same exploration objectives across runs. When no finer-grained objective can be attributed within a function or class and its definition line remains uncovered, \sys uses that function or class as a coarser-grained exploration target.

\begin{algorithm}[t]
\caption{Coverage-Gap Attribution with Constraint-Oriented Objectives}
\label{alg:linemap}
\begin{algorithmic}[1]
\Require Root node $n_{\text{root}}$ of $G$, uncovered lines $L_{\text{miss}}$
\Ensure Exploration objectives $\mathcal{T}$
\State $\mathcal{T} \gets \emptyset$
\Function{Traverse}{$n$, inherited outcomes $\mathcal{C}$}
    \If{$L_{\text{direct}}(n) \cap L_{\text{miss}} \neq \emptyset$}
        \State $\Phi \gets \bigwedge_{c \in \mathcal{C}} c$
        \State add $(n, \Phi, L_{\text{direct}}(n) \cap L_{\text{miss}})$ to $\mathcal{T}$
    \EndIf
    \For{each child $u$ of $n$}
        \State $\mathcal{C}_{u} \gets \mathcal{C} \cup \{\textsc{Outcome}(n,u)\}$
        \State \Call{Traverse}{$u$, $\mathcal{C}_{u}$}
    \EndFor
\EndFunction
\State \Call{Traverse}{$n_{\text{root}}$, $\emptyset$}
\State \Return $\mathcal{T}$
\end{algorithmic}
\end{algorithm}

\begin{figure*}[t]
    \centering
    \includegraphics[width=\textwidth]{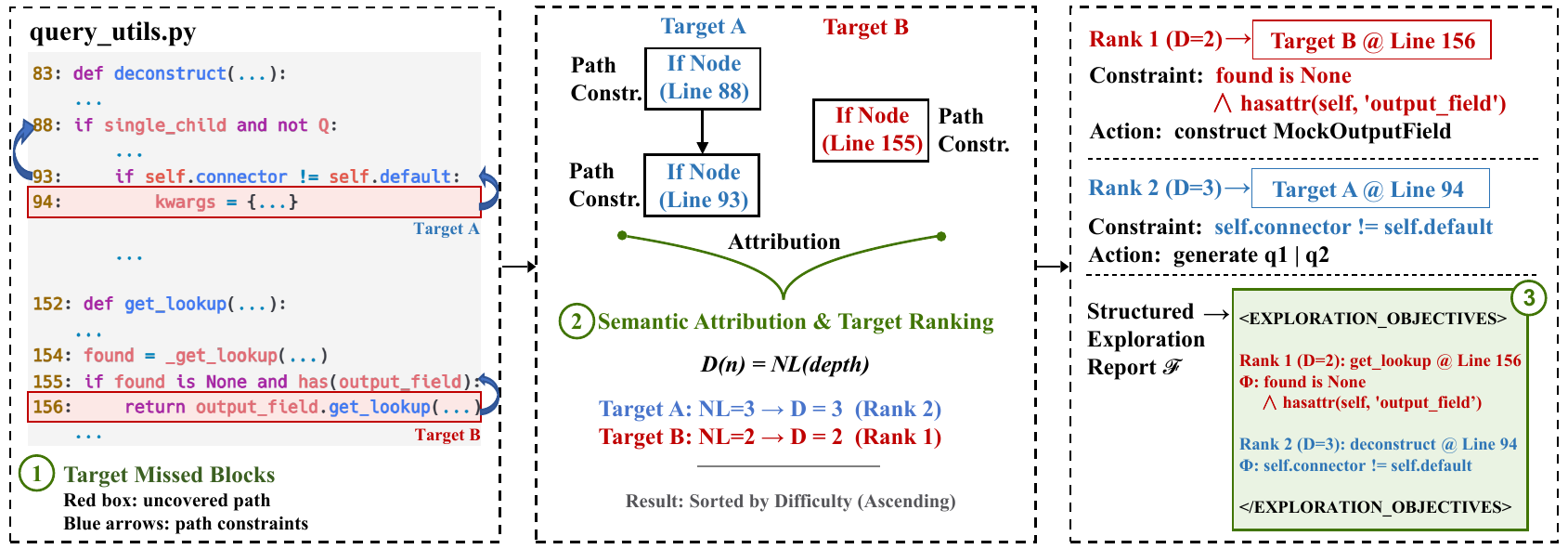}
    \caption{Demo Case of Constraint-Oriented Feedback Synthesis.}
    \label{fig:feedback_example}
\end{figure*}

\noindent
\(\bullet\)
{\bf Constraint-Oriented Feedback Synthesis.}
\sys then serializes the attributed objectives into a structured coverage report $\mathcal{F}$.
This report consolidates five critical components: \ding{182} the \textit{target location} (governing construct and uncovered lines), \ding{183} the \textit{reachability condition} $\Phi$, \ding{184} the \textit{coverage evidence} (current status and missed blocks), \ding{185} an \textit{exploration difficulty score}, and \ding{186} a \textit{suggested action} derived from the node type, such as making the branch condition true.

To support budget-aware exploration, \sys estimates difficulty based on control-flow nesting depth: $D(n) = NL(n)$, where $NL(n)$ is the nesting level of node $n$~\cite{harrison1981nesting}.
Targets with lower $D(n)$ require satisfying fewer inherited constraints and are thus considered easier to reach.
To efficiently improve test coverage, \sys employs an easy-first policy, sorting objectives by ascending $D(n)$ and prioritizing easier objectives first, ensuring that the agent accumulates steady executable coverage gains before tackling deeply nested, complex behaviors.

\autoref{fig:feedback_example} traces this stage on two uncovered targets in \texttt{query\_utils.py}. The analyzer attributes Target A (line 94) to the branch at line 93, which lies inside the branch at line 88, and attributes Target B (line 156) to the branch at line 155. The two targets have nesting levels 3 and 2, so the easy-first policy ranks Target B first. \sys records these objectives in the report $\mathcal{F}$ and pairs each with an action derived from its governing construct. The Action lines in \autoref{fig:feedback_example} state these operations, and the agent implements them as test edits, constructing a \texttt{MockOutputField} for Target B and generating \texttt{q1 $\vert$ q2} for Target A.

By converting passive execution traces into actionable exploration objectives, this module effectively guides test suite refinement.
During this process, once an iteration successfully expands coverage or fixes an execution failure, the verified trajectory is collected and summarized by the \textit{Experience Memory System} module for cross-task reuse.

\subsection{Experience Memory System}
\label{subsec:memory}

To address the third limitation of repeated failures, \sys introduces a dual-track Experience Memory System that accumulates reusable repository conventions and debugging experiences over time.
To systematically understand the knowledge bottleneck in the large-scale test suite generation, we manually analyze 253 generation trials (76 successful, 121 partially successful, and 56 failed instances) sampled from the \textsc{TestGenEval-Lite} and \textsc{RepoExploreBench} datasets across diverse repositories.
We observe that similar errors easily occur in LLM test case generation for the same reasons (e.g., violating library specifications or using incorrect import methods), while some successful trials can include insights for solving these errors.
Motivated by this, \sys maintains a dual-track memory architecture (i.e., constraint memory and refinement memory) to reuse the intra-repository convention knowledge and cross-repository failure-resolution knowledge in test suite generation.

\noindent
\(\bullet\)
{\bf Constraint Memory.}
This track captures repository-specific conventions (e.g., fixture organization, mocking strategies, and dependency setups) derived from successful generation iterations.
Complementing the static structural priors extracted in~\autoref{subsec:static}, this memory provides the intra-repository knowledge that is empirically validated and experience-driven.
Formally, each entry in this track is a tuple $\langle r, \mathbf{e}, \mathcal{P}, t \rangle$, where $r$ is the testing rule, $\mathbf{e}$ is its semantic embedding, $\mathcal{P}$ denotes the software repository, and $t$ is the timestamp.
Before generation, \sys retrieves entries associated with the target repository and injects them into the agent context together with the structural context $\mathcal{S}_{str}$.
After a generated suite succeeds and improves coverage, \sys summarizes the verified trajectory with an LLM into repository-scoped conventions. Each rule states the testing framework practice that tests must follow and names the practice to avoid.

\noindent
\(\bullet\)
{\bf Refinement Memory.}
This track stores globally reusable insights derived from execution failures and their verified successful refinements.
When execution fails, \sys initiates Just-in-Time (JIT) retrieval by building a query from the tail of the execution output. It keeps the exception classes and the FAIL, ERROR, and Traceback lines found there, and uses the tail text itself when no such signature appears. \sys embeds this query, ranks the refinement entries by cosine similarity, and injects the highest ranked entries that exceed the retrieval threshold $\tau$ into the context of the next repair attempt.
Each verified entry abstracts a causal error-resolution chain:
\begin{equation}
R = \bigl(E,\;A \rightarrow \texttt{success}\bigr),
\end{equation}
where $E$ denotes the error context and $A$ denotes the transformative actions that fixed the test suite.
To maximize cross-task generalizability, \sys strips instance-specific artifacts (e.g., file paths, line numbers) to retain only the underlying refinement rationale.
Strict evidence filtering ensures that only demonstrably successful refinements are preserved, reducing the risk of storing speculative debugging advice.

\noindent
\(\bullet\)
{\bf Memory Maintenance and Lifecycle.}
To prevent unbounded growth and redundancy, the memory system implements a background manager that continuously deduplicates and merges compatible entries prior to insertion.
Specifically, \sys maintains a separate merge threshold on embedding similarity for each track, \(\theta_c\) for constraint memory and \(\theta_r\) for refinement memory, so that constraint memory merges entries more broadly due to shared convention terminology while refinement memory keeps a stricter threshold to preserve nuanced error contexts.
More implementation details are in~\autoref{sec:setup}.

At the workflow level, this dual-track system completes the autonomous accumulation loop. Constraint Memory prevents the repetitive rediscovery of local conventions, while Refinement Memory accelerates failure recovery.
Together with structural analysis and coverage-guided feedback, these memories help transform isolated test generation trials into a persistently evolving, experience-driven exploration process.

\section{Evaluation}
\label{sec:eval}

This section aims to answer three research questions (RQs).

\textbf{RQ1: (Effectiveness)} How effective is \sys in test suite generation compared to baselines?

\textbf{RQ2: (Ablation Study)} What is the individual contribution of each module of \sys to the overall performance?

\textbf{RQ3: (Configurable Parameters)} What is the impact of different configurable parameters in \sys?

\subsection{Setup}
\label{sec:setup}

\noindent
\textbf{Benchmarks.}
We evaluate \sys on two repository-scale benchmarks: \textsc{TestGenEval-Lite}~\cite{jain2024testgeneval} and \textsc{RepoExploreBench}~\cite{amayuelas2026planning}.
\textsc{TestGenEval-Lite} contains 160 file-level targets derived from SWE-bench~\cite{jimenez2024swebench} across 11 Python repositories (e.g., Django and SymPy).
\textsc{RepoExploreBench} complements it with 93 target modules from 9 widely used packages (e.g., \texttt{flask} and \texttt{pydantic}) executed in isolated Docker environments, emphasizing more challenging repository structures such as deeper import chains, richer class hierarchies, and configuration-dependent behaviors.

\noindent
\textbf{Baselines and Models.}
We compare against the strongest reproducible baselines under the benchmark protocols adopted in this work.
\ding{182} \textit{Zero-shot} directly generates tests without structural analysis, execution feedback, or experience memory.
\ding{183} \textit{TestForge}~\cite{jain2025testforge} is the strongest published test-generation baseline on \textsc{TestGenEval-Lite}.
\ding{184} \textit{CovQValue}~\cite{amayuelas2026planning} is the state-of-the-art repository exploration method on \textsc{RepoExploreBench}.
Note that it generates print-based exploration scripts rather than assertion-based test suites.
We use its original outputs directly to avoid altering its evaluation protocol, so its Pass@1 is not directly comparable with \sys.

We omit Panta~\cite{gu2026panta} because it targets Java projects, TestWeaver~\cite{le2026testweaver} because it assumes the CodaMosa benchmark infrastructure, and CoverUp~\cite{pizzorno2025coverup} because its evaluation protocol is tightly coupled with the CodaMosa/MuTAP infrastructure. Detailed comparisons are provided in the artifact.

We use Qwen3.5-Flash~\cite{qwen35} as the default backbone for all methods because it is open and cost-effective. We additionally compare against Claude Sonnet 4.6~\cite{claude46sonnet} on a randomly selected subset of 30 \textsc{TestGenEval-Lite} instances.

\noindent
\textbf{Metrics.}
We evaluate the generated test suites from three perspectives: executability, structural exploration, and fault-revealing effectiveness.
\ding{182} \textit{Any Pass@1} measures whether at least one generated test executes successfully, and \textit{All Pass@1} requires every generated test in the suite to execute successfully~\cite{jain2024testgeneval}.
\ding{183} We report \textit{Line Coverage} for both benchmarks and additionally report \textit{Branch Coverage} on \textsc{RepoExploreBench}~\cite{amayuelas2026planning,jain2024testgeneval}. We include this metric because branch-level exploration is the focus of \textsc{RepoExploreBench}.
\ding{184} We report \textit{Mutation Score} (MS), computed with \texttt{cosmic-ray} as the ratio of killed to valid mutants. Mutation testing is widely regarded as a stronger proxy for fault-detection capability than structural coverage alone~\cite{jia2010analysis,papadakis2019mutation,just2014defects4j}.

\noindent
\textbf{Implementation Details.}
\sys is implemented in Python 3.12 on top of OpenHands 1.2.1~\cite{opendevin2024}, which manages containerized execution and agentic tool interactions.
Structural Analysis parses the target file with Python's \texttt{ast} module. It records class and function names, parameter names with annotations and defaults, return annotations, and the first docstring line, omits function bodies, lists non-standard-library imports as dependency constraints, and records the exception types that each function raises. The extractor runs once per target file and does not open the imported modules. Coverage-Guided Feedback prioritizes exploration by control-flow nesting depth. Each objective carries an action that follows from the attributed node type. A missed function definition maps to calling or initializing the name, a branch predicate to making the condition true or false, a loop to executing its body, and a try block to raising the guarded exception.
The LLM temperature is fixed at 0.2 and the maximum interaction budget is 25 iterations~\cite{jain2025testforge}.
Memory entries are embedded with \texttt{text-embedding-v4}~\cite{qwen_embedding_v4} and merged when cosine similarity exceeds the corresponding threshold ($\theta_c=0.80$ and $\theta_r=0.85$, evaluated in RQ3). Refinement retrieval selects the highest-ranked entries with cosine similarity above $\tau=0.60$.
Per-action timeouts are 120s (generation) and 600s (execution); mutation testing uses \texttt{cosmic-ray} with a 3,600s timeout.
Constraint Memory is per-repository, whereas Refinement Memory is shared within each benchmark.

\noindent
\textbf{Statistical Strategy.}
We use bootstrap resampling~\cite{mooney1993bootstrapping} and the Wilcoxon signed-rank test where applicable for key paired comparisons reported in this paper.

\subsection{RQ1: Effectiveness}
\label{sec:rq1}

\noindent
\textbf{Experiment Design.}
To evaluate the overall effectiveness of \sys, we conduct a comparison experiment between \sys and three baselines on two benchmarks (mentioned in~\autoref{sec:setup}).
All evaluated methods operate under an identical interaction budget (capped at 25 iterations) and use the same execution environment to ensure a fair comparison.
\autoref{tab:overall_results} reports the performance across three metrics. Any Pass@1 evaluates the executability of generated tests, Line Coverage measures structural exploration, and Mutation Score assesses the fault-revealing capability of generated test suites.
Additionally, to further validate the effectiveness of \sys, we compare \sys (driven by Qwen3.5-Flash) with one of the most powerful closed-source LLMs, Claude Sonnet 4.6 (zero shot), on a randomly selected subset of 30 \textsc{TestGenEval-Lite} instances, and~\autoref{tab:claude_results} shows the comparison results.

\begin{table*}[t]
\centering
\footnotesize
\caption{Overall performance comparison on two datasets. \scriptsize{(Bold and italic mark the best and second-best results among methods that are directly comparable on the metric. Mutation denotes Mutation Score. $^{\dagger}$ CovQValue generates exploration scripts (print-based, no assertions), whereas EvoTest generates assertion-based test suites, making their `Pass@1' values not comparable.)}}
\label{tab:overall_results}

\renewcommand{\arraystretch}{1.2}
\setlength{\tabcolsep}{4pt}

\begin{tabular*}{\textwidth}{@{\extracolsep{\fill}}lccccccc@{}}
\toprule
\multirow{2}{*}{\textbf{Method}} &
\multicolumn{3}{c}{\textbf{TestGenEval-Lite}} &
\multicolumn{4}{c}{\textbf{RepoExploreBench}} \\
\cmidrule(lr){2-4}
\cmidrule(lr){5-8}
& Any Pass@1 & Line Coverage & Mutation
& Any Pass@1 & Line Coverage & Branch Coverage & Mutation \\
\midrule

Zero-shot
& 57.50\%
& 41.67\%
& 28.60\%
& 75.27\%
& 54.43\%
& 42.22\%
& 21.66\% \\

TestForge
& \textit{73.75\%}
& \textit{58.75\%}
& \textit{41.59\%}
& \textit{84.95\%}
& \textit{62.03\%}
& \textit{49.62\%}
& \textit{24.39\%} \\

CovQValue
& 80.00\%$^{\dagger}$
& 38.14\%
& 30.08\%
& 95.70\%$^{\dagger}$
& 34.82\%
& 13.31\%
& 7.85\% \\

\textbf{\textsc{EvoTest} (Ours)}
& \textbf{90.00\%}
& \textbf{69.31\%}
& \textbf{59.22\%}
& \textbf{92.47\%}
& \textbf{74.40\%}
& \textbf{63.58\%}
& \textbf{29.75\%} \\

\bottomrule
\end{tabular*}
\end{table*}

\begin{table}[t]
\centering
\caption{Comparison with a stronger native LLM baseline on a 30-instance subset of \textsc{TestGenEval-Lite}. Mutation denotes Mutation Score.}
\label{tab:claude_results}
\renewcommand{\arraystretch}{1.1}
\resizebox{\columnwidth}{!}{
\begin{tabular}{lcccc}
\toprule
Method & Any Pass@1 & All Pass@1 & Line Coverage & Mutation \\
\midrule
Claude Sonnet 4.6 & 60.00\% & 10.00\% & 49.00\% & 39.43\% \\
\sys & \textbf{86.67\%} & \textbf{23.33\%} & \textbf{63.80\%} & \textbf{55.91\%} \\
\bottomrule
\end{tabular}
}
\end{table}

\noindent
\textbf{Analysis.}
As shown in \autoref{tab:overall_results}, \sys consistently achieves the strongest overall effectiveness across both benchmarks, outperforming TestForge on all reported metrics and achieving the highest structural coverage and mutation score among all compared methods.
Specifically, on \textsc{TestGenEval-Lite}, \sys achieves 90.00\% Any Pass@1, 69.31\% Line Coverage, and a Mutation Score of 59.22\%, exhibiting absolute improvements of 16.25, 10.56, and 17.63 percentage points over TestForge, respectively. Wilcoxon signed-rank tests confirm that these improvements are statistically significant on Any Pass@1 ($p<0.001$), Line Coverage ($p=0.014$), and Mutation Score ($p<0.001$). Paired bootstrap resampling gives 95\% confidence intervals of [8.12, 24.38] and [4.39, 17.06] percentage points for the Any Pass@1 and Line Coverage gaps, respectively.

Although CovQValue reports a higher Any Pass@1 on \textsc{RepoExploreBench}, this metric is not directly comparable because it measures the executability of exploration scripts rather than assertion-based tests (see~\autoref{sec:setup}). On metrics that reflect structural exploration and fault-revealing capability, \sys dominates CovQValue: 69.31\% vs.\ 38.14\% in Line Coverage and 59.22\% vs.\ 30.08\% in Mutation Score on \textsc{TestGenEval-Lite}; 74.40\% vs.\ 34.82\% in Line Coverage and 29.75\% vs.\ 7.85\% in Mutation Score on \textsc{RepoExploreBench}. These results indicate that while unconstrained exploration scripts can easily traverse happy paths, they fail to achieve deep structural exploration or establish meaningful test oracles.

In addition, as shown in \autoref{tab:claude_results}, even when instantiated with a substantially cheaper model (Qwen3.5-Flash), \sys consistently outperforms the powerful closed-source LLM Claude Sonnet 4.6 across all reported effectiveness metrics on the sampled subset. This indicates that the effectiveness gains of \sys stem largely from its repository-aware design rather than from the raw reasoning capability of the underlying LLM.

Furthermore, \sys remains highly cost-efficient, costing only \$0.03--\$0.04 per instance across all evaluations. Compared with Claude Sonnet 4.6, \sys is 11.33$\times$ cheaper (\$0.03 vs.\ \$0.34 per instance) while achieving higher effectiveness. Under the same Qwen3.5-Flash backbone, \sys incurs a cost comparable to TestForge (\$0.04 per instance) while substantially improving Any Pass@1 (90.00\% vs.\ 73.75\%) and Line Coverage (69.31\% vs.\ 58.75\%), and remains around three times cheaper than CovQValue (\$0.11 per instance). These results show that the additional multi-turn interactions introduced by \sys translate into productive repository exploration rather than unnecessary inference overhead.

\begin{figure}[t]
\centering
\includegraphics[width=\linewidth]{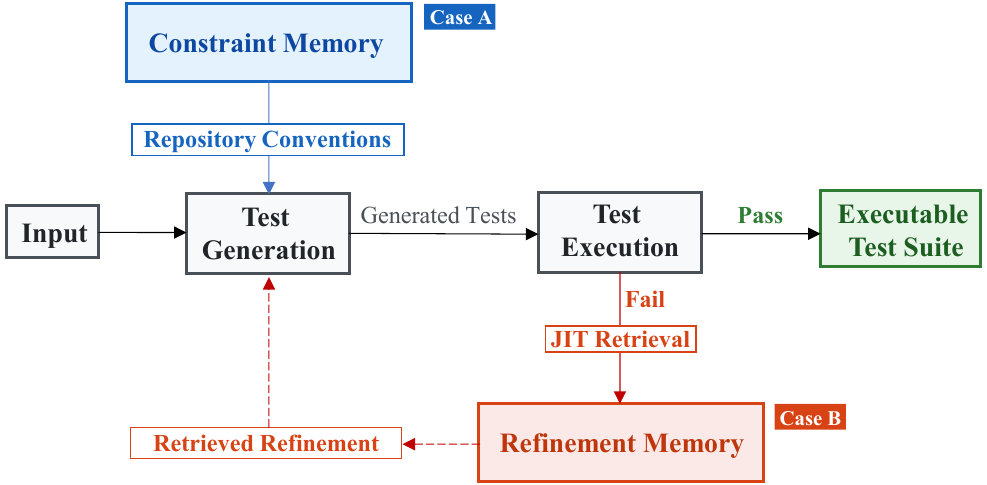}
\caption{Complementary roles of the two memory tracks.}
\label{fig:memory_roles}
\end{figure}

\noindent
\textbf{Case Study.}
To understand how the two memory tracks contribute to repository-aware test suite generation, we examine one representative case for each memory type.
Their complementary roles are illustrated in \autoref{fig:memory_roles}.

\noindent
\(\bullet\)
\textit{Case A: Constraint Memory (SymPy).}
We study \texttt{sympy\_\_sympy-13031-146}, which targets \texttt{sympy/matrices/sparse.py}.
SymPy uses a custom test runner (\texttt{bin/test}) that discovers only module-level \texttt{test\_*} functions, while methods defined inside classes are ignored.
Constraint Memory stores repository-specific testing conventions, including the rule that tests should be implemented as standalone \texttt{test\_*} functions instead of class methods.
Following these conventions, \sys generates 75 standalone test functions with inline imports.
All generated tests are discovered by the runner, with 70 passing, resulting in 86.87\% line coverage and a 100\% mutation score.
By comparison, TestForge organizes its generated tests into 22 classes containing 70 test methods.
Although the generated test logic is valid, none of the class-based tests are discovered by \texttt{bin/test}, yielding 0\% line coverage and 0\% mutation score.
This example shows that reusing repository-specific testing conventions keeps later tasks from repeating the same test-discovery errors, directly addressing the third limitation (repeated failures) identified in~\autoref{sec:intro}.

\noindent
\(\bullet\)
\textit{Case B: Refinement Memory (SymPy).}
We study \texttt{sympy\_\_sympy-12419-178}, which targets \texttt{sympy/matrices/expressions/matexpr.py}.
During execution, the generated test suite triggers a \texttt{ShapeError} caused by incompatible matrix dimensions.
The failure activates the JIT retrieval mechanism, which retrieves relevant debugging experiences from previous tasks.
The two most relevant entries, both from \texttt{scikit-learn}, emphasize validating operand shape compatibility in linear algebra operations.
Immediately after retrieval, the agent revises \texttt{test\_matexpr.py} and adjusts its testing strategy to avoid invalid shape operations.
The following execution succeeds, allowing the agent to continue refining the suite through four additional iterations.
The final test suite contains 4,477 lines and achieves 92.57\% line coverage together with a 100\% mutation score.
TestForge generates a substantially smaller suite containing 655 lines and reaches 90.09\% line coverage.
This example illustrates that Refinement Memory provides reusable debugging knowledge that can be transferred across repositories during test refinement, directly addressing the third limitation (repeated failures) identified in~\autoref{sec:intro}.

\noindent
\(\bullet\)
\textit{Quantified Validation.}
The observations from the two case studies are consistent with the overall benchmark results.
We manually inspect failed executions and categorize them by their primary failure causes.
Compared with TestForge, \sys reduces structural failures, including tests that cannot be discovered by the target test runner, from 13.12\% to 5.00\% and eliminates import-related execution failures (4.38\%$\rightarrow$0.00\%). The reduction in these failure modes directly improves test executability, increasing Any Pass@1 from 73.75\% to 90.00\%.
Additional execution trajectories and retrieved memory examples are included in the artifact.

\finding{
\sys effectively generates test suites for target repositories and significantly outperforms TestForge on both benchmarks. It not only achieves superior end-to-end test executability (up to 92.47\% Any Pass@1) but also achieves deeper and more fault-revealing exploration (up to a 17.63 percentage point absolute improvement in Mutation Score over TestForge).
}

\subsection{RQ2: Ablation Study}
\label{sec:rq2}
\noindent
\textbf{Experiment Design.}
We conduct the component ablations on our primary benchmark, \textsc{TestGenEval-Lite}, under the same test-generation and evaluation protocol as the main comparison. The overall comparison in \autoref{tab:overall_results} covers both benchmarks.
Each variant removes one architectural component while keeping the remaining pipeline unchanged to ensure a fair comparison.
Specifically, \textit{- w/o Structural Analysis} removes the explicit structural context extracted before test generation; \textit{- w/o Coverage-Guided Feedback} replaces semantic constraint-oriented exploration objectives with raw coverage signals; \textit{- w/o Constraint Memory} and \textit{- w/o Refinement Memory} disable the corresponding memory tracks individually; and \textit{- w/o Both Memories} disables the entire experience memory system.
\autoref{tab:ablation} reports Any Pass@1, Line Coverage, and Mutation Score for all variants.

\begin{table}[t]
\centering
\caption{Ablation study on \textsc{TestGenEval-Lite}. Best results are highlighted in \textbf{bold}. Mutation denotes Mutation Score.}
\label{tab:ablation}
\renewcommand{\arraystretch}{1.1}
\setlength{\tabcolsep}{4pt}
\resizebox{\columnwidth}{!}{
\begin{tabular}{lccc}
\toprule
Method & Any Pass@1 & Line Coverage & Mutation \\
\midrule
\textbf{\sys} & \textbf{90.00\%} & \textbf{69.31\%} & \textbf{59.22\%} \\
- \textit{w/o Structural Analysis} & 85.00\% & 64.34\% & 51.72\% \\
- \textit{w/o Coverage-Guided Feedback} & 88.75\% & 65.83\% & 55.24\% \\
- \textit{w/o Constraint Memory} & 83.75\% & 63.05\% & 50.23\% \\
- \textit{w/o Refinement Memory} & 85.00\% & 65.16\% & 52.44\% \\
- \textit{w/o Both Memories} & 83.12\% & 63.89\% & 49.09\% \\
\bottomrule
\end{tabular}
}
\end{table}

\noindent
\textbf{Analysis.}
As shown in~\autoref{tab:ablation}, removing any component leads to measurable performance degradation.
These results indicate that each module contributes to the overall effectiveness of repository-aware test suite generation, with complementary rather than redundant contributions.
Specifically, disabling \textit{Structural Analysis} causes a significant performance drop, reducing Any Pass@1 and Mutation Score by 5.00 and 7.49 percentage points, respectively.
This highlights the importance of explicit structural grounding.
Without prior knowledge of callable interfaces and dependency requirements, the agent wastes the interaction budget on invalid test constructions and hallucinated imports, failing to reach meaningful repository behaviors. This behavior aligns with the first limitation discussed in~\autoref{sec:intro}, showing that explicit structural grounding helps eliminate structurally invalid tests and enables meaningful repository exploration.
Removing \textit{Coverage-Guided Feedback} also degrades performance across all metrics.
Although the drop in Any Pass@1 is relatively small (1.25 percentage points), Line Coverage and Mutation Score suffer notable absolute declines of 3.48 and 3.98 percentage points, respectively.
By converting coverage gaps into constraint-oriented exploration objectives, the agent focuses on semantically meaningful execution paths instead of unguided exploration. This directly addresses the second limitation in~\autoref{sec:intro} by turning coarse coverage statistics into actionable exploration guidance.

To check attribution quality independently of coverage gains, we audit 50 attributions, 25 from each of the two strata defined by the median lines of code of the target files. All 50 attributions match the source on condition-code consistency, branch direction, line ownership, and the target action.

The dual-track memory design also proves necessary.
Disabling either memory individually consistently degrades overall effectiveness.
Removing Constraint Memory reduces Line Coverage from 69.31\% to 63.05\% and Mutation Score from 59.22\% to 50.23\%. Violating repository conventions can stop tests before they reach the target code, limiting both structural coverage and fault detection.
Removing Refinement Memory also degrades both metrics, to 65.16\% Line Coverage and 52.44\% Mutation Score. Refinement Memory transfers successful repair strategies across tasks, helping the agent resolve recurring failures and devote more of its interaction budget to further test refinement.
When both memories are disabled, Mutation Score further drops to 49.09\%, confirming that the two memory tracks provide complementary rather than redundant benefits. This supports the third limitation discussed in~\autoref{sec:intro}, showing that reusing repository conventions and debugging experiences improves effectiveness across related tasks.

\finding{Each module contributes to at least one major quality dimension, with Experience Memory showing the largest drops in Any Pass@1, Line Coverage, and Mutation Score when removed.}

\subsection{RQ3: Configurable Parameters}
\label{sec:rq3}

\begin{figure}[t]
    \centering
    \includegraphics[width=\columnwidth]{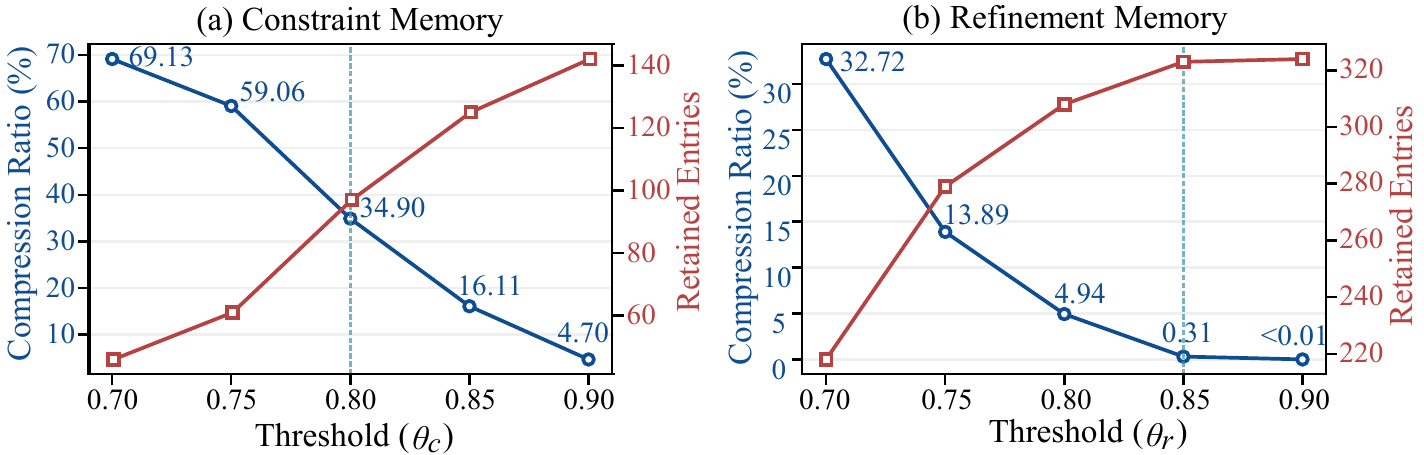}
    \caption{Sensitivity of memory organization to merge thresholds.}
    \label{fig:rq3_memory}
\end{figure}

\begin{figure}[t]
    \centering
    \includegraphics[width=\columnwidth]{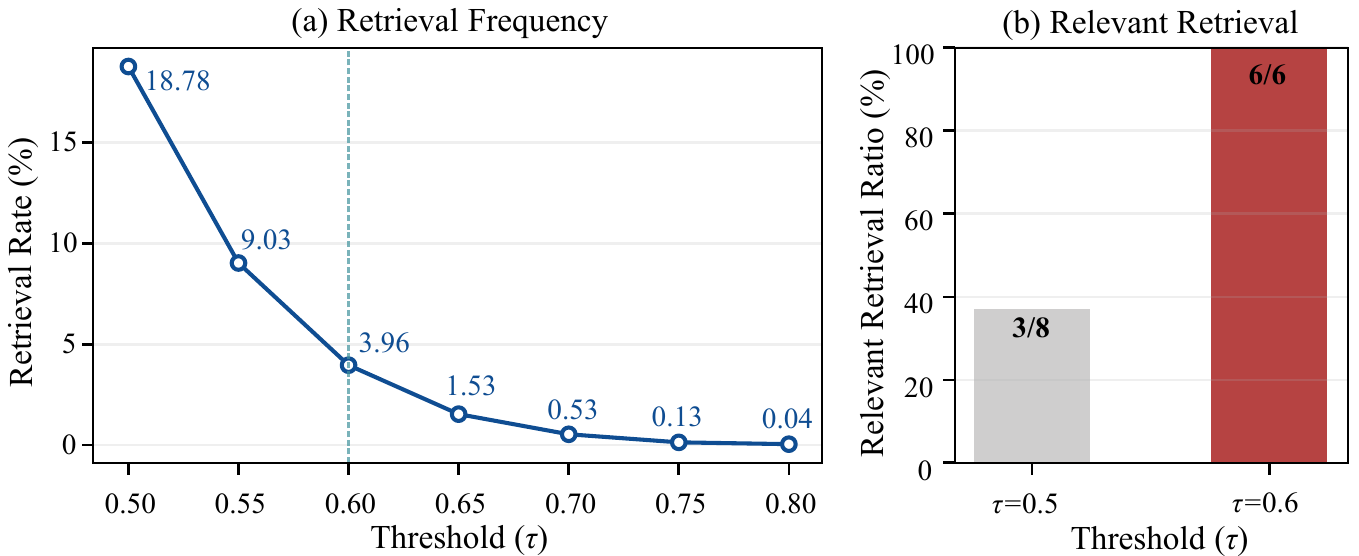}
    \caption{Sensitivity of the JIT retrieval threshold $\tau$. (a) Retrieval frequency. (b) Relevant retrieval.}
    \label{fig:rq3_retrieval}
\end{figure}

\noindent
\textbf{Experiment Design.}
We evaluate the sensitivity of three configurable parameters in \sys: the Constraint Memory merge threshold ($\theta_c$), the Refinement Memory merge threshold ($\theta_r$), and the JIT retrieval threshold ($\tau$). We vary $\theta_c$ and $\theta_r$ from 0.70 to 0.90 to measure memory compression and retained memory size after consolidation, and vary $\tau$ from 0.50 to 0.80 to analyze retrieval frequency and relevance.
Retrieval relevance is assessed through manual inspection of all retrieved memories under $\tau=0.50$ (8 memories) and $\tau=0.60$ (6 memories), where relevance is defined as addressing the current execution failure or providing directly applicable debugging guidance. Higher thresholds produce too few retrievals (below 1\% after $\tau=0.70$) for meaningful manual analysis.

\noindent
\textbf{Analysis.}
~\autoref{fig:rq3_memory}(a) and ~\autoref{fig:rq3_memory}(b) illustrate the impact of merge thresholds on memory organization.
For Constraint Memory, the merge threshold directly controls the trade-off between memory compactness and memory diversity. As shown in~\autoref{fig:rq3_memory}(a), increasing $\theta_c$ from 0.70 to 0.90 enlarges the retained memory pool from 46 to 142 entries while reducing the compression ratio from 69.13\% to 4.70\%. Lower thresholds aggressively remove redundant testing conventions, whereas higher thresholds preserve more repository-specific knowledge at the cost of storage overhead. We therefore adopt $\theta_c=0.80$, which reduces storage by 34.90\% while retaining most collected testing conventions.
In contrast, Refinement Memory exhibits substantially lower redundancy. As shown in~\autoref{fig:rq3_memory}(b), increasing $\theta_r$ from 0.70 to 0.90 expands the retained memory pool from 218 to 324 entries. Since refinement memories capture diverse repository-specific debugging experiences rather than reusable conventions, aggressive consolidation risks merging semantically distinct repair strategies. For example, decreasing $\theta_r$ from 0.85 to 0.70 reduces the retained pool from 323 to 218 entries. We therefore adopt the conservative threshold $\theta_r=0.85$, which preserves virtually all collected refinements. This contrasts with Constraint Memory, where consolidation is beneficial due to higher convention redundancy.

As shown in~\autoref{fig:rq3_retrieval}, increasing $\tau$ from 0.50 to 0.80 reduces the retrieval rate from 18.78\% to 0.04\%, a reduction of more than two orders of magnitude. Manual inspection further shows that lowering the threshold from 0.60 to 0.50 increases retrieval frequency but introduces unrelated memories, with only 3 of 8 retrieved memories being relevant, whereas all six memories retrieved at $\tau=0.60$ are relevant. Thresholds above 0.60 rarely trigger retrieval (below 1\% after $\tau=0.70$), making manual assessment statistically uninformative. We therefore adopt $\tau=0.60$ as a practical balance between retrieval frequency and relevance.

\finding{
The configurable parameters mainly affect memory organization and retrieval behavior. Lower merge thresholds effectively consolidate Constraint Memory, whereas Refinement Memory favors conservative preservation due to its lower redundancy. Lower retrieval thresholds increase retrieval opportunities at the cost of relevance, whereas higher thresholds substantially reduce retrieval frequency, revealing a practical trade-off.
}

\section{Discussion}
\label{sec:discuss}

\noindent
{\bf Additional Reference Agents.}
We implemented two reference agents on the same scaffold and evaluated them on all 160 \textsc{TestGenEval-Lite} instances under the protocol described in \autoref{sec:setup}. The first maintains an episodic reflection file across attempts~\cite{shinn2023reflexion}, and the second retrieves developer-written tests from other instances of the same repository~\cite{lewis2020retrieval}. They reach 78.12\% and 78.75\% Any Pass@1, 60.09\% and 60.47\% Line Coverage, and 45.94\% and 48.44\% Mutation Score, against 90.00\%, 69.31\%, and 59.22\% for \sys under the same interaction budget.

\noindent
{\bf Threats to Validity.}
\ding{182} \textit{Internal.}
Sequential instance processing within the same repository allows \sys to accumulate repository-level memory before evaluating later instances, potentially favoring \sys over stateless baselines. With both memory tracks disabled, \sys still reaches 83.12\% Any Pass@1 and 49.09\% Mutation Score on \textsc{TestGenEval-Lite} (\autoref{tab:ablation}), above every baseline in \autoref{tab:overall_results}.
\ding{183} \textit{External.}
Evaluation is limited to Python repositories with Qwen3.5-Flash as the primary backbone. Effectiveness may vary for other languages, build systems, or proprietary codebases. The 30-instance Claude comparison provides preliminary cross-model evidence but has limited statistical power.
\ding{184} \textit{Construct.}
Line Coverage and Mutation Score are established proxies for test quality but do not fully capture real-world fault-detection capability. We report both to provide complementary perspectives. Because CovQValue generates exploration scripts rather than assertion-based test cases, Pass@1 is not directly comparable across the two paradigms; we therefore rely on Line Coverage and Mutation Score for cross-paradigm assessment.

\noindent
{\bf Future Work.}\ding{182} \textit{Toward true repository-level test generation.}
\sys focuses on repository-aware test suite generation, where agents generate tests for a given target using repository context. A more ambitious direction is true repository-level test generation, where agents autonomously decide what to test, how to allocate testing effort, and how to maximize repository-wide testing effectiveness. Progress toward this goal is currently limited by the lack of benchmarks that evaluate autonomous test planning, cross-file reasoning, and long-horizon repository exploration at repository scale~\cite{testexplora2026}.
\ding{183} \textit{Toward lifelong test generation agents.}
As testing agents operate across increasingly diverse repositories, scalable experience accumulation becomes a central challenge. Future work may explore hierarchical memory architectures, adaptive forgetting mechanisms, and cross-repository knowledge transfer, enabling agents to continuously improve their testing capabilities over time and evolve from repository-aware generators into lifelong software engineering agents. The dual-track memory design in \sys provides a natural foundation for this direction by explicitly separating repository-specific conventions from debugging experience, which may facilitate future exploration of cross-repository knowledge organization. Such agents would not only generate tests but also autonomously refine their testing strategies based on accumulated repository-wide experience.
\ding{184} \textit{Toward multilingual test generation.}
We focus on Python because it offers the most mature repository-scale test generation benchmarks~\cite{jain2024testgeneval,amayuelas2026planning}. The three modules of \sys rely on syntax trees, coverage reports, and execution logs, which are available in other languages in principle. Extending \sys to other languages is a valuable direction for future work.

\section{Conclusion}
\label{s:conclusion}

This paper proposes \sys, a self-evolving agent for repository-aware test suite generation.
To overcome the limitations of existing methods, \sys integrates structural repository analysis, constraint-oriented coverage feedback, and a dual-track experience memory system into a common closed-loop agent workflow.
This design transforms isolated test synthesis into a persistent, experience-driven exploration process.
Our evaluations on two benchmarks show the effectiveness and practical value of \sys, which consistently outperforms state-of-the-art baselines in test executability, structural exploration, and fault-revealing capability.

\section{Data Availability}
We have released the necessary results and scripts in~\cite{evotestrepo}.

\bibliographystyle{IEEEtran}
\bibliography{references}


\end{document}